\documentclass[twocolumn]{aastex701}
\usepackage{graphicx}
\usepackage{amsmath}
\usepackage{mhchem}
\usepackage{multirow}

\newcommand{\pd}[2]{\frac{\partial #1}{\partial #2}}
\newcommand{\Sx}{S_{\mathrm{X}}}
\newcommand{\Sxi}{S_{\mathrm{X,i}}}
\newcommand{\Sxn}{S_{\mathrm{X,n}}}

\newcommand{\Xneu}{X_{\mathrm{n}}}
\newcommand{\Xion}{X_{\mathrm{i}}}

\newcommand{\nX}{n_{\mathrm{X}}}
\newcommand{\nXi}{n_{\mathrm{X,i}}}
\newcommand{\nXn}{n_{\mathrm{X,n}}}

\newcommand{\xiX}{\xi_{\mathrm{X}}}

\newcommand{\xiXcie}{\xi_{\mathrm{X}}^{\mathrm{CIE}}}
\newcommand{\nelec}{n_{\mathrm{e}}}
\newcommand{\GamX}{\Gamma_{\mathrm{X}}}
\newcommand{\CX}{C_{\mathrm{X}}}
\newcommand{\alphaX}{\alpha_{\mathrm{X}}}

\newcommand{\apa}{a_{\mathrm{p, Alfv\acute{e}n}}}
\newcommand{\apk}{a_{\mathrm{p, kink}}}
\newcommand{\wk}{\langle W_{\rm k} \rangle}

\begin{document}

\title{Role of kink waves in the first ionization potential effect through element-transport calculations}

\author[orcid=0000-0002-0169-3211,sname='Washinoue']{Haruka Washinoue}
\altaffiliation{}
\affiliation{Pioneering Research Institute, RIKEN, 2-1, Hirosawa, Wako, Saitama 351-0198, Japan}
\email[show]{haruka.washinoue@riken.jp}  

\author[orcid=0000-0001-9628-4113, sname='Van Doorsselaere']{Tom Van Doorsselaere} 
\affiliation{Centre for mathematical Plasma Astrophysics, Department of Mathematics, KU Leuven, Celestijnenlaan 200B, B-3001 Leuven, Belgium}
\email{}

\author[orcid=0009-0002-6432-0532, sname='Banovi\'{c}']{Luka Banovi\'{c}} 
\affiliation{Centre for mathematical Plasma Astrophysics, Department of Mathematics, KU Leuven, Celestijnenlaan 200B, B-3001 Leuven, Belgium}
\email{}

\author[orcid=0000-0003-0774-9084, sname='To']{Andy S. H. To} 
\affiliation{European Space Agency (ESA), European Space Research and Technology Centre (ESTEC), Keplerlaan 1, 2201 AZ Noordwijk, the Netherlands}
\affiliation{Université Paris-Saclay, CNRS, Institut d’Astrophysique Spatiale Orsay, France}
\email{}



\begin{abstract}

Solar and stellar coronae exhibit elemental abundance anomalies relative to their photospheres, known as the first ionization potential (FIP) effect. 
While the ponderomotive force associated with magnetohydrodynamic waves is widely considered a leading mechanism to explain this effect, 
the contribution of kink waves in structured magnetic flux tubes remains poorly understood.
To investigate their role in producing the FIP effect, we formulate a kink-wave ponderomotive-force model and incorporate it into an element-transport calculation along a one-dimensional coronal loop.
Our results show that kink waves can produce elemental fractionation, as Alfv\'{e}n waves do in conventional ponderomotive-force models. 
We also find that the flux-tube filling factor is a key parameter controlling the resulting elemental fractionation in the kink-wave model.
These findings highlight the potential contribution of kink waves to the formation of coronal abundance anomalies.

\end{abstract}

\keywords{\uat{Solar abundances}{1474} --- \uat{Solar chromosphere}{1479} --- \uat{Solar corona}{1483}}


\section{Introduction} \label{sec:introduction}

Solar and stellar coronae show elemental abundances that are distinct from those of their photospheres. 
This abundance anomaly is widely known as the first ionization potential (FIP) effect, which was originally identified in the solar atmosphere \citep{Pottasch1963, Meyer1985}. 
The phenomenon is characterized by the systematic enhancement of low-FIP elements (typically below $\sim 10$~eV) relative to high-FIP elements. 
Subsequent spectroscopic observations have shown that this FIP-dependent fractionation is commonly present not only in various solar structures \citep{Feldman1992, Laming2015} but also across the coronae of other late-type stars \citep[e.g.,][]{Drake1997, Wood2010, Seli2022}.

Clarifying the physical origin of the FIP effect is essential for understanding plasma and energy transport in stellar atmospheres.
Because elemental fractionation likely occurs in the partially ionized chromosphere, it provides constraints on how material is transported into the overlying corona.
Elemental composition also serves as a useful tracer of the source regions of the solar wind \citep{Brooks2011, Reames2018, Laming2019ApJ, Koukras2025, Slimane2026}.
In addition to its diagnostic value, the coronal abundance pattern can affect the thermal structure of the corona, since changes in metallicity modify the radiative cooling efficiency of coronal plasma.
This abundance feedback influences the thermodynamics and emission of the corona \citep{Suzuki2018, Washinoue2023, Benavitz2025, Washinoue2026}.
Understanding the FIP effect is therefore a key step toward linking the physical evolution of coronal and heliospheric plasmas to their observational signatures.

\begin{figure*}[t]
    \centering
    \includegraphics[width=\textwidth]{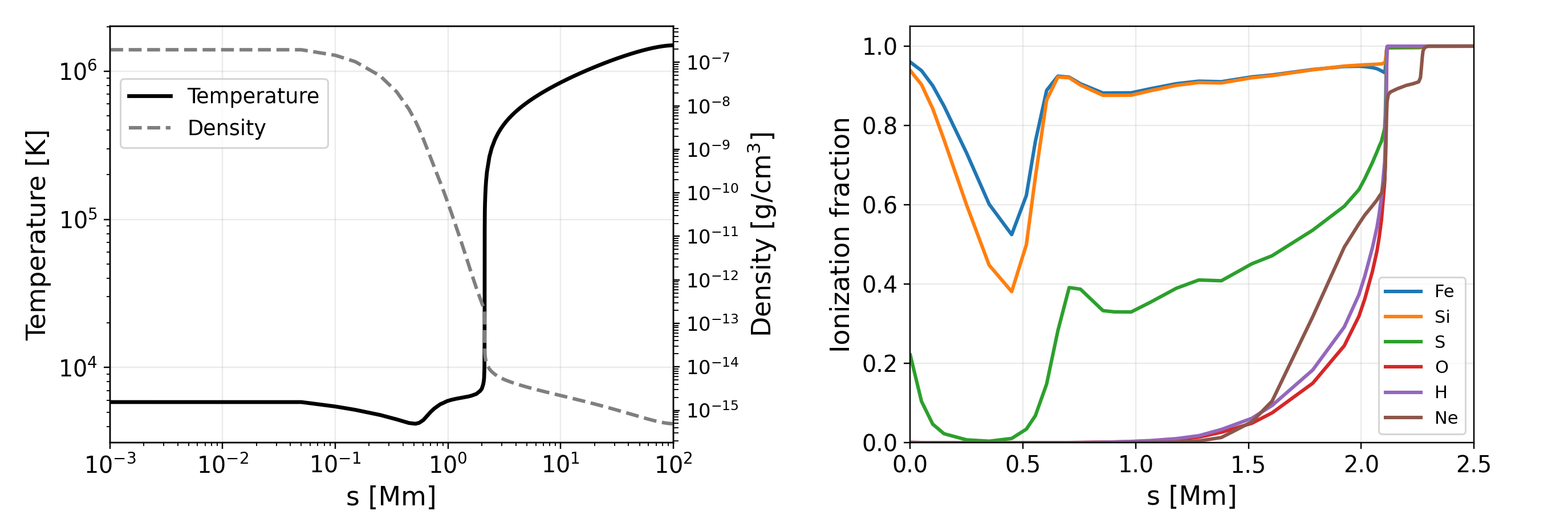}
    \caption{(Left) Temperature and density profiles of the modeled atmosphere. (Right) Ionization fraction, $\xi_{\rm X}$, for Fe, Si, S, O, H and Ne as a function of position.}
    \label{fig:atmospheric_profile}
\end{figure*}

The ponderomotive force is currently the leading mechanism to explain the FIP effect \citep{Laming2004, Laming2009, Laming2015}.
In this framework, magnetohydrodynamic (MHD) waves exert a time-averaged force on ions, driving ion-neutral separation within the partially ionized chromospheric plasma. 
Since low-FIP elements are predominantly ionized in the chromosphere while high-FIP elements remain largely neutral, the ponderomotive force preferentially transports low-FIP ions upward into the corona. 
This theoretical model potentially provides a unified explanation for diverse elemental abundance patterns observed in stellar atmospheres.

Among MHD wave modes, Alfv\'{e}n and fast-mode waves can produce ponderomotive forces that contribute to ion-neutral fractionation.
Alfv\'{e}n waves have been widely investigated as drivers of the ponderomotive force responsible for the FIP effect \citep{Laming2004, Laming2009, Dahlburg2016, Martinez-Sykora2023, To2026}.
Fast-mode waves have also been investigated, particularly in models of the inverse FIP effect \citep{Laming2021}.

In structured magnetic flux tubes, kink waves are a particularly relevant transverse mode.
They displace the flux tube as a whole and are widely observed in various coronal and chromospheric structures \citep{VanDoorsselaere2008, Pietarila2011, Anfinogentov2013, Lim2023, Gao2026}. 
A recent observational study has also suggested a connection between transverse MHD waves and abundance fractionation.
\citet{Lee2025} detected transverse MHD waves in the chromosphere and found that these waves were associated with coronal FIP fractionation, supporting a possible role of the ponderomotive force in producing the FIP effect.
Despite these observational indications, the specific role of kink waves in generating the ponderomotive force and the resulting elemental fractionation remains largely unexplored.

In this study, we investigate the FIP effect driven explicitly by kink waves. 
We formulate the ponderomotive acceleration associated with kink waves and incorporate it into an element-transport calculation along a one-dimensional coronal loop. 
We also perform an element-transport calculation using a conventional Alfv\'{e}n-wave model as a reference case under the same background atmospheric conditions.
Through this modeling, we examine whether kink waves can produce coronal abundance biases comparable to solar observations.

This paper is organized as follows. 
In Section \ref{sec:model}, we outline the atmospheric setup and describe formulations of the ponderomotive acceleration driven by Alfv\'{e}n and kink waves.
In Section \ref{sec:transport}, we present the element transport model that incorporates the ponderomotive force. 
The numerical results are presented in Section \ref{sec:results}. 
Finally, we provide a discussion and summary of our findings in Section \ref{sec:summary}.

\section{Model setup} \label{sec:model}

We model a one-dimensional coronal loop rooted in the photosphere at both footpoints. 
The field-aligned coordinate \(s\) describes the loop structure, with a total loop length of \(200\,{\rm Mm}\). 
The computational domain encompasses the photosphere, chromosphere, transition region, and corona.

\subsection{Atmospheric structure} \label{subsec:atmosphere}

We construct a quiet-Sun atmospheric model by combining a semi-empirical chromospheric structure with a hydrostatic coronal loop model. 
For the lower atmosphere where the temperature $T < 2 \times 10^4\,\mathrm{K}$, we adopt the VAL-C atmospheric model \citep{Vernazza1981}. 
Above this temperature, the temperature and density structures are extended into a hydrostatic corona, where the profiles are determined by the energetic balance between heating, thermal conduction, and radiative cooling \citep{Rosner1978} (see Section~\ref{subsubsec:kink_waves}). 
This model provides the time-independent background temperature and density profiles. 
The left panel of Figure~\ref{fig:atmospheric_profile} shows the profiles along one half of the loop.

We prescribe the magnetic-field strength along the loop to account for flux-tube expansion. 
We adopt the flux-tube expansion profile from Equation (2) of \citet{Washinoue2022}, which uses a bridging function to smoothly connect the photospheric and coronal values.
The magnetic-field strength is expressed as $B(s)=B_{\mathrm{ph}}/A(s)$, where $A(s)$ is the dimensionless flux-tube expansion factor normalized to unity at the photosphere.
In this study, we set the magnetic-field strength at the photosphere to $B_{\mathrm{ph}}=10^3 \mathrm{G}$ and that in the corona to $B_{\mathrm{cor}}=20 \mathrm{G}$.

\subsection{Ionization fractions} \label{subsec:ionfrac}

We model the ionization fraction of each element as a function of the field-aligned coordinate $s$. 
Each element X is divided into a neutral component, $\Xneu$, and an ionized component, $\Xion$. 
Here, $\Xion$ represents the total ionized population of element X summed over all charge states, rather than a specific ion. 
The ionization fraction $\xiX$ is defined as
\begin{equation}
    \xiX \equiv \frac{\nXi}{\nX},
\end{equation}
where $\nX = \nXn + \nXi$ is the total number density of element X.

To model the ionization states across the entire atmosphere, we implement a hybrid ionization model. 
This model accounts for the shifting physical regimes by smoothly transitioning among local thermodynamic equilibrium (LTE), photoionization equilibrium (PE), and collisional ionization equilibrium (CIE). 
In the photosphere where the plasma is close to thermal equilibrium, we estimate the ionization fraction using the Saha equation ($\xiX^{\mathrm{LTE}}$). 
In the chromosphere, we calculate the local PE ($\xiX^{\mathrm{ph}}$) by balancing photoionization, electron-impact ionization, and radiative recombination. 
Note that the ionization fraction in the region responsible for element fractionation is predominantly governed by this regime.
In the transition region and corona, we adopt the CIE values ($\xiXcie$) calculated using the CHIANTI atomic database \citep{Dere1997,Dere2009,Dere2023}.
These regimes are connected along the loop using transition functions.
The forms of these functions and specific rate coefficients used in the ionization models are detailed in Appendix~\ref{appendix:ion_model}.

The ionization fractions for representative elements are plotted in the right panel of Figure~\ref{fig:atmospheric_profile}. 
Low-FIP elements (e.g., Fe and Si) are partially ionized within the photosphere and low chromosphere. 
In contrast, high-FIP elements remain predominantly neutral in these layers and only begin to ionize in the upper chromosphere.

\begin{figure*}
    \centering
    \includegraphics[width=\textwidth]{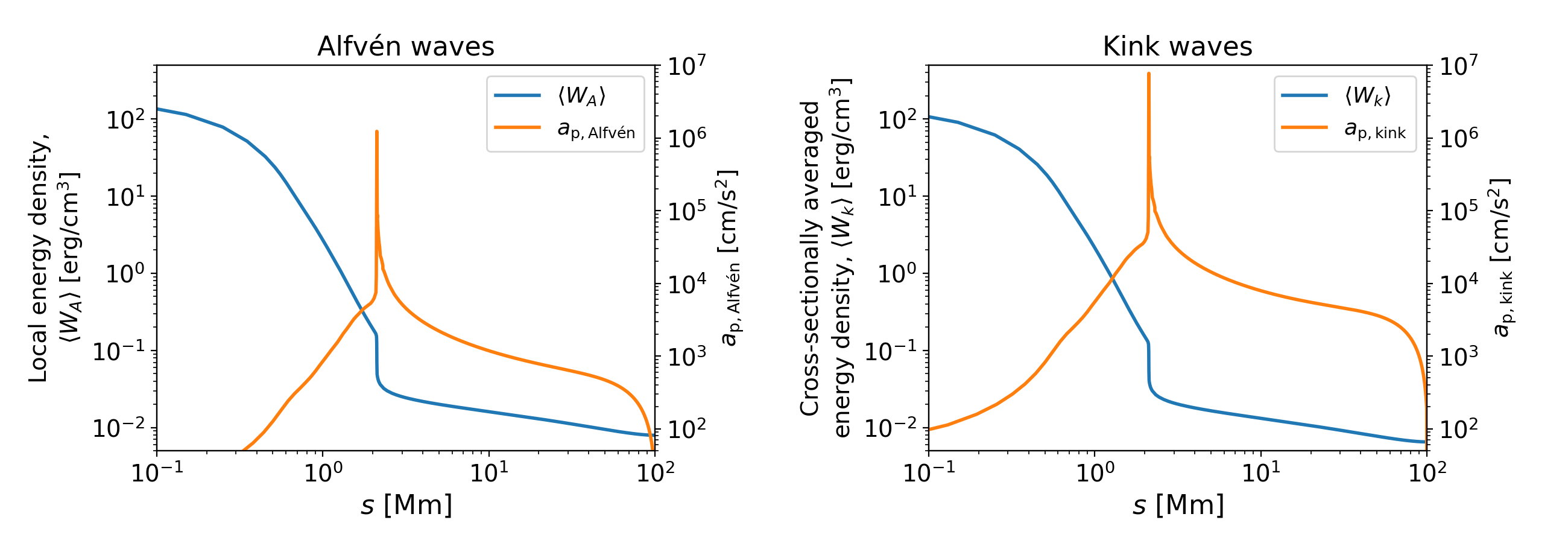}
    \caption{Phase-averaged wave-energy density (blue) and ponderomotive acceleration (orange) profiles for the Alfv\'{e}n-wave reference model (left) 
    and the kink-wave model (right). The Alfv\'{e}n-wave energy density, $\langle W_A \rangle$, is locally defined, whereas the kink-wave energy density, 
    $\langle W_k\rangle$, is averaged over the flux-tube cross section.}
    \label{fig:energy_density}
\end{figure*}

\subsection{Ponderomotive acceleration} \label{subsec:pond_acc}

In this study, elemental fractionation associated with the FIP effect is driven by the ponderomotive force.
While previous studies have predominantly focused on Alfv\'{e}n-wave models \citep[e.g.,][]{Laming2004}, here we extend the framework to describe the ponderomotive acceleration associated with kink waves.
We first introduce an Alfv\'{e}n-wave case as a reference calculation and then formulate the corresponding kink-wave case for a structured flux tube.

The ponderomotive force originates from the spatial gradient of the wave electric-field energy \citep{Lundin2006}. 
In the low-frequency limit, where the wave frequency $\omega$ is much smaller than the ion gyrofrequency $\Omega_i$ ($\omega \ll \Omega_i$), the force exerted on a single ion is given by \citep{Laming2009,Laming2015}
\begin{equation}
    F_{\rm p} = \frac{m_i c^2}{4} \pd{}{s} \left( \frac{\delta E_\perp^2}{B^2} \right), \label{eq_fp}
\end{equation}
where $m_i$ is the ion mass, $c$ is the speed of light, and $\delta E_\perp$ is the peak transverse wave electric field. 

The corresponding ponderomotive acceleration ($a_{\rm p} = F_{\rm p}/m_i$) becomes independent of the ion mass in this low-frequency regime.
For transverse MHD waves satisfying the ideal MHD approximation, the perpendicular velocity perturbation relates to the electric field by
\begin{equation}
\delta E_\perp = \frac{\delta v_\perp B}{c},
\end{equation}
where $\delta v_\perp$ denotes the peak velocity amplitude. 
Substituting this relation into Equation~(\ref{eq_fp}) yields the velocity-based ponderomotive acceleration:
\begin{equation}
    a_{\rm p} = \frac{1}{4} \pd{}{s} \left( \delta v_\perp^2 \right). \label{eq:ap_velocity_base}
\end{equation}
This provides a common basis for evaluating the ponderomotive acceleration associated with Alfv\'{e}n and kink waves.
In the following subsections, we describe $a_{\rm p}$ in terms of the macroscopic wave energy densities for Alfv\'{e}n and kink waves.

\subsubsection{Alfv\'{e}n waves} 
\label{subsubsec:alfven_waves}

For the case of Alfv\'{e}n waves, we consider a linear wave under the WKB approximation. 
In this model, we assume volume-filling Alfv\'{e}n waves.
This yields the phase-averaged total wave energy density as
\begin{equation}
    \langle W_{\rm A} \rangle = \frac{1}{2} \rho \delta v_\perp^2, \label{eq:UA_definition}
\end{equation}
where the factor of $1/2$ arises from the phase averaging of the squared wave amplitude. 
Again we note that $\delta v_\perp$ is the peak velocity amplitude.
Substituting Equation~(\ref{eq:UA_definition}) into Equation~(\ref{eq:ap_velocity_base}), the ponderomotive acceleration is expressed in terms of $\langle W_{\rm A} \rangle$:
\begin{equation}
    \apa = \frac{1}{2} \pd{}{s} \left( \frac{\langle W_{\rm A} \rangle}{\rho} \right). \label{eq:ap_alfven_energy}
\end{equation}
In our modeling framework, we consider steady, unidirectional WKB propagation without wave reflection or damping. 
Under these assumptions, the wave energy transport equation reduces to
\begin{equation}
\frac{d}{ds}\left[A(s)v_A \langle W_A\rangle\right]=0,
\end{equation}
where $A(s)$ is the dimensionless flux-tube expansion factor defined in Section~\ref{subsec:atmosphere}
and $v_{\rm A} = B/\sqrt{4\pi \rho}$ is the local Alfv\'{e}n speed.
This equation corresponds to the steady, undamped, and reflection-free limit of Equation (67) in \cite{VanDoorsselaere2025} for a static background atmosphere.

Integrating this equation and specifying the wave energy flux $F_{A,\mathrm{ph}}$ at the photospheric boundary, we obtain
\begin{equation}
    \langle W_A\rangle =\frac{F_{A,\mathrm{ph}}}{A(s) v_A }. \label{eq:UA_flux}
\end{equation}
We adopt $F_{A,\mathrm{ph}}=10^8$ erg cm$^{-2}$ s$^{-1}$ as an input energy flux. 
The resulting spatial profiles of $\langle W_{\rm A} \rangle$ and $\apa$ are illustrated in the left panel of Figure~\ref{fig:energy_density}.


\subsubsection{Kink waves} \label{subsubsec:kink_waves}

For kink waves, the ponderomotive acceleration is evaluated by considering the specific geometry and collective dynamics of the oscillating flux tubes. 
Because a kink oscillation displaces both the internal and external plasmas of the flux tubes, the effective inertia must be formulated in terms of the internal and external plasma densities, $\rho_i$ and $\rho_e$ \citep{VanDoorsselaere2014, VanDoorsselaere2020}. 

To express the ponderomotive acceleration in terms of the wave energy density, we define the spatially averaged kink-wave energy density, $\wk$, as:
\begin{equation}
    \wk = \frac{W_{\rm k}}{\pi d^2}, \label{eq:Wk_averaged}
\end{equation}
where $W_{\rm k}$ is the cross-sectionally integrated wave energy density for a single flux tube, and $d$ is the characteristic spacing radius between neighboring tubes. 
$W_{\rm k}$ is expressed as \citep{VanDoorsselaere2025}:
\begin{equation}
    W_{\rm k} = \frac{1}{2} \pi R^2 \left[ \rho_i + \rho_e(1-f) \right] \delta v_{\perp, \rm k}^2, \label{eq:Wk_single}
\end{equation}
where $R$ is the radius of a single flux tube, and $\delta v_{\perp, \rm k}$ is the peak transverse velocity amplitude of the kink oscillation. 
By substituting Equation~(\ref{eq:Wk_single}) into Equation~(\ref{eq:Wk_averaged}) and introducing the filling factor defined by \citet{VanDoorsselaere2014}:
\begin{equation}
    f = \left(\frac{R}{d}\right)^2,
\end{equation}
we obtain the phase- and cross-sectionally averaged energy density:
\begin{equation}
    \wk = \frac{1}{2} f \left[ \rho_i+\rho_e(1-f) \right] \delta v_{\perp, \rm k}^2. \label{eq:Uk}
\end{equation}

By substituting Equation~(\ref{eq:Uk}) into the velocity-based relation (Equation~\ref{eq:ap_velocity_base}), we obtain the kink-wave ponderomotive acceleration as a function of the wave energy density:
\begin{equation}
    \apk = \frac{1}{2} \pd{}{s} \left[ \frac{\wk}{f\left[\rho_i+\rho_e (1-f)\right]} \right]. \label{eq:ap_kink}
\end{equation}
Equation~(\ref{eq:ap_kink}) demonstrates that the kink-wave ponderomotive acceleration depends not only on the spatial gradient of the wave energy density, but also on both the filling factor $f$ and the density contrast between the internal and external plasmas.
We will discuss the dependence of these parameters on FIP effect in Section~\ref{sec_frac_kink}.

In this study, we construct the profile of $\wk$ using a static coronal loop model. 
The corona is assumed to be in hydrostatic equilibrium, with its thermal structure determined by the balance between heating, thermal conduction, and radiative cooling \citep{Rosner1978, Serio1981}. 
In the present model, the amount of heating and kink wave energy density are coupled through the kink-wave energy transport equation adopted in the UAWSoM model \citep{VanDoorsselaere2025}.
Further details of this coronal model are presented in \citet{Banovic2026}.
The coronal kink-wave model assumes a constant flux-tube cross section.
For the fiducial flux-tube parameters, we adopt an internal-to-external density ratio of $\rho_{\rm i}/\rho_{\rm e}=5.0$ and a filling factor of $f=0.1$.

The coronal solution provides the kink-wave energy density profile in the high-temperature region of the loop. 
We connect this solution to the lower atmosphere at $T=10^5$ K. 
In our adopted expansion profile, the cross-sectional area varies by only $\sim 4\%$ between this connection point and the loop apex, 
supporting the constant-cross-section approximation in the coronal model.
Below the connection point, we adopt the steady, undamped limit of the kink-wave energy transport equation \citep[Equation 68 in][]{VanDoorsselaere2025}.
As in the Alfv\'{e}n-wave case, conservation of the cross-section-integrated wave energy flux gives
\begin{equation}
\frac{d}{ds}\left[A(s)c_k \langle W_k\rangle\right]=0,
\end{equation}
where $c_k$ is the kink speed. 
This equation is integrated from the connection point to obtain the wave energy density profile in the lower atmosphere.

As a fiducial case, the spatial profiles of $\wk$ and $\apk$ are illustrated in the right panel of Figure~\ref{fig:energy_density}. 
The kink-wave energy density decreases with height, while the ponderomotive acceleration increases toward the upper chromosphere and develops a sharp peak near the transition region.
For the kink-wave model, the relationship between the spatially averaged wave energy density and the local transverse velocity amplitude additionally depends on the filling factor and the internal and external plasma densities (Equation~\ref{eq:Uk}). 
For a fixed spatially averaged kink-wave energy density, a smaller filling factor concentrates the wave energy into a smaller fraction of the cross section, 
increasing the local transverse velocity amplitude and consequently the ponderomotive acceleration.

\section{element-transport calculation} \label{sec:transport}

\subsection{Passive scalar formulation} \label{subsec:passive_scalar}

We model the transport of each element X as a passive scalar tracking fluid motion on the background atmosphere. 
Because the abundances of the trace elements X are sufficiently small relative to hydrogen, we neglect the back-reaction of their ionization states on the background electron density.

For a given element \(X\), the passive scalar \( \Sx \) acts as an abundance tracer weighted by the background mass density, defined as
\begin{equation}
    \Sx = \rho A_{\mathrm{X}},
\end{equation}
where $A_{\mathrm{X}}$ is the abundance of element X relative to hydrogen ($n_{\mathrm{X}}/n_{\mathrm{H}}$). 
The background mass density is fixed in time, whereas $A_X$ evolves due to elemental transport.
We initialize the abundance with the solar photospheric value adopted from \citet{Asplund2021}.
Under this formulation, the ratio of the evolved passive scalar to the background density, $\Sx/\rho$, directly quantifies the local elemental abundance variations relative to the initial photospheric value.

To evaluate elemental fractionation, we decompose $\Sx$ into ionized and neutral components based on the local ionization fraction:
\begin{equation}
    \Sx = \Sxi + \Sxn,
\end{equation}
where $\Sxi$ and $\Sxn$ denote the density-weighted abundance tracers for the ionized and neutral populations, respectively.

\subsection{Transport equations} \label{subsec:transport_eq}

We next formulate the time evolution of each element along the magnetic loop.
The governing transport equations for the ionized and neutral populations are written as follows:
\begin{align}
    \pd{\Sxi}{t} = 
    &- \pd{}{s} \left(\Sxi u_{\mathrm{X}}\right) \nonumber \\
    &+ \pd{}{s} \left[ \rho D_{\mathrm{eff}} \pd{}{s} \left(\frac{\Sxi}{\rho}\right) \right] 
    + \frac{\xiX \Sx - \Sxi}{\tau_{\mathrm{relax, X}}}, \label{eq:transport_ion} \\
    \pd{\Sxn}{t} = 
    &\pd{}{s} \left[ \rho D_{\mathrm{eff}} \pd{}{s} \left(\frac{\Sxn}{\rho}\right) \right] 
    + \frac{(1-\xiX)\Sx - \Sxn}{\tau_{\mathrm{relax, X}}}, \label{eq:transport_neutral}
\end{align}
where $u_{\mathrm{X}}$ is the drift velocity of the ionized component, $D_{\mathrm{eff}}$ is the element-independent effective mixing coefficient, $\xi_X$ is the local equilibrium ionization fraction calculated in Section~\ref{subsec:ionfrac}, and $\tau_{\mathrm{relax, X}}$ is the effective ionization-recombination timescale (see Equation \ref{eq:tau_relax}).

We evaluate the drift velocity by balancing the ponderomotive acceleration with collisional drag:
\begin{equation}
    u_{\mathrm{X}} = \frac{a_{\mathrm{p}}}{\nu_{\mathrm{X,i}}}, \label{eq:drift_velocity}
\end{equation}
where $\nu_{\mathrm{X,i}}$ is the collision frequency. 
Specifically, $\nu_{\mathrm{X,i}}$ is determined by the sum of the collision frequencies of the ion with background protons and neutral hydrogen atoms: $\nu_{\mathrm{X,i}} = \nu_{\mathrm{ion}, p} + \nu_{\mathrm{ion}, \mathrm{H}}$, which are calculated following Equations~(15) and (16) in \citet{Laming2004}.

The first term on the right-hand side of Equation~(\ref{eq:transport_ion}) describes the selective advection of ions driven by the ponderomotive drift velocity $u_{\mathrm{X}}$. Because this drift acts on the ions, it drives the system away from local ionization equilibrium. 

The second-to-last terms in Equations~(\ref{eq:transport_ion}) and (\ref{eq:transport_neutral}) account for the diffusive redistribution along the loop. 
Here, the effective mixing coefficient is modeled as :
\begin{equation}
    \ln D_{\mathrm{eff}}(T) = (1-w_{\mathrm{diff}})\ln D_{\mathrm{ch}} + w_{\mathrm{diff}} \ln D_{\mathrm{cor}}.
\end{equation}
$D_{\mathrm{ch}}$ and $D_{\mathrm{cor}}$ are the diffusion constants in the chromosphere and corona. 
We set $D_{\mathrm{ch}}=10^{11}$ cm$^2$ s$^{-1}$ and $D_{\mathrm{cor}}=10^{15}$ cm$^2$ s$^{-1}$ in this study.
The temperature-dependent weight function is described by
\begin{equation}
w_{\mathrm{diff}}(T) = \frac{1}{2} [ 1 + \tanh ( (T-T_{\mathrm{tr}})/\Delta T_{\mathrm{tr}} ) ],
\end{equation}
where $T_{\mathrm{tr}}=10^5$ K and $\Delta T_{\mathrm{tr}}=5\times 10^4$ K. 

The last terms in both equations represent the relaxation due to ionization and recombination, which drive $\Sxi$ and $\Sxn$ back toward their local equilibrium configurations, $\xiX \Sx$ and $(1-\xiX)\Sx$, respectively.
The effective timescale for the chemical relaxation is determined as a function of position and species:
\begin{equation}
    \tau_{\mathrm{relax, X}}(s) = \frac{1}{R_{\mathrm{i}}(s) + R_{\mathrm{n}}(s)},
    \label{eq:tau_relax}
\end{equation}
where $R_{\mathrm{i}}$ and $R_{\mathrm{n}}$ are the ionization and recombination rates, respectively. 
The reaction rates are calculated using the CHIANTI atomic database \citep{Dere2023}.
Because the sum of these relaxation terms vanishes identically, the total abundance tracer $\Sx$ is conserved within the computational domain.

\begin{figure}
    \centering
    \includegraphics[width=\columnwidth]{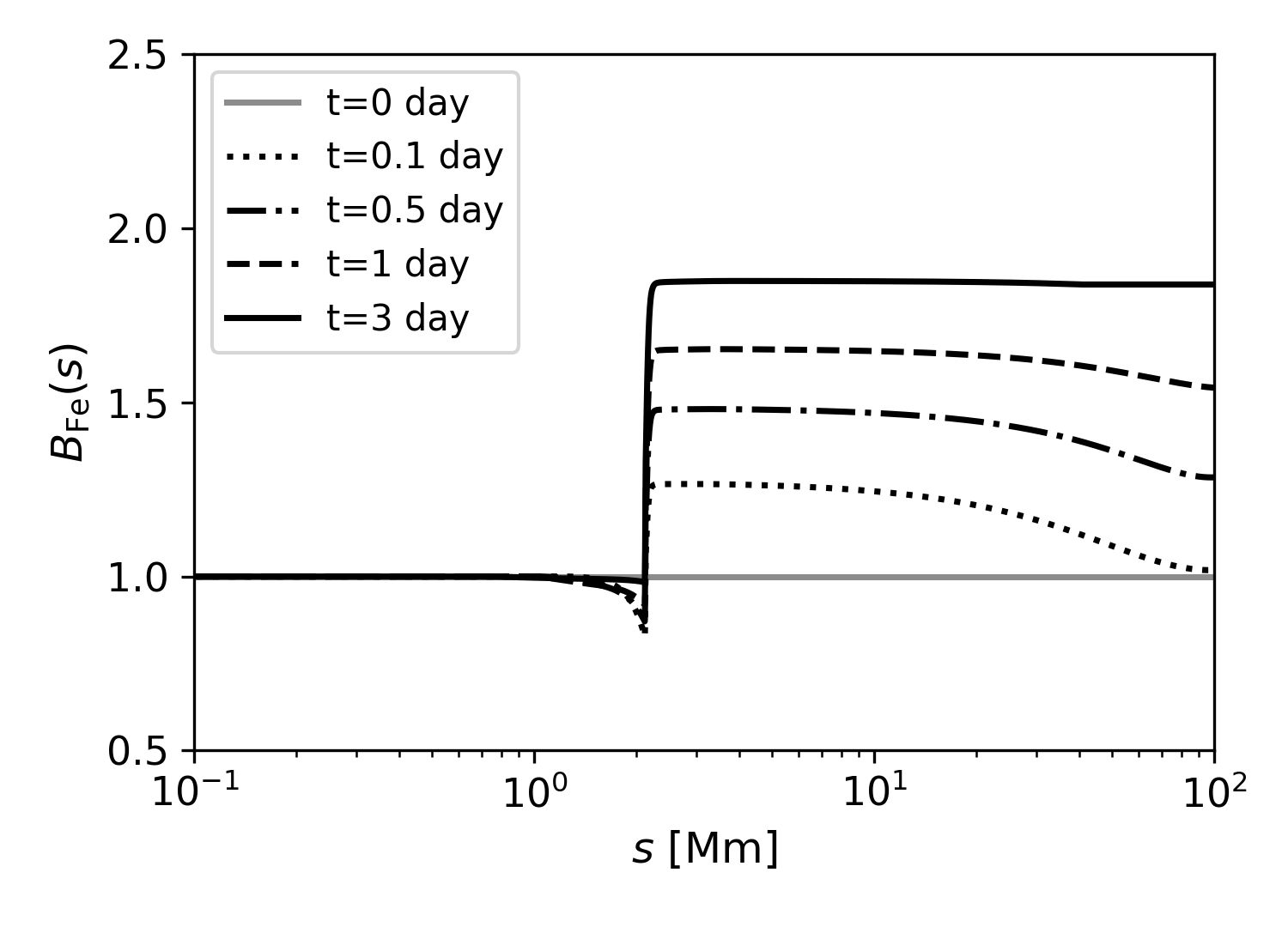}
    \caption{Spatial distribution of the Fe/O bias, $B_{\mathrm{Fe}}(s)$, along the loop at five different times from $t=0$ to 3 days.}
    \label{fig:feo_multi_time}
\end{figure}
\begin{figure*}[t]
    \centering
    \begin{minipage}[t]{0.48\textwidth}
    \centering
    \includegraphics[width=\linewidth]{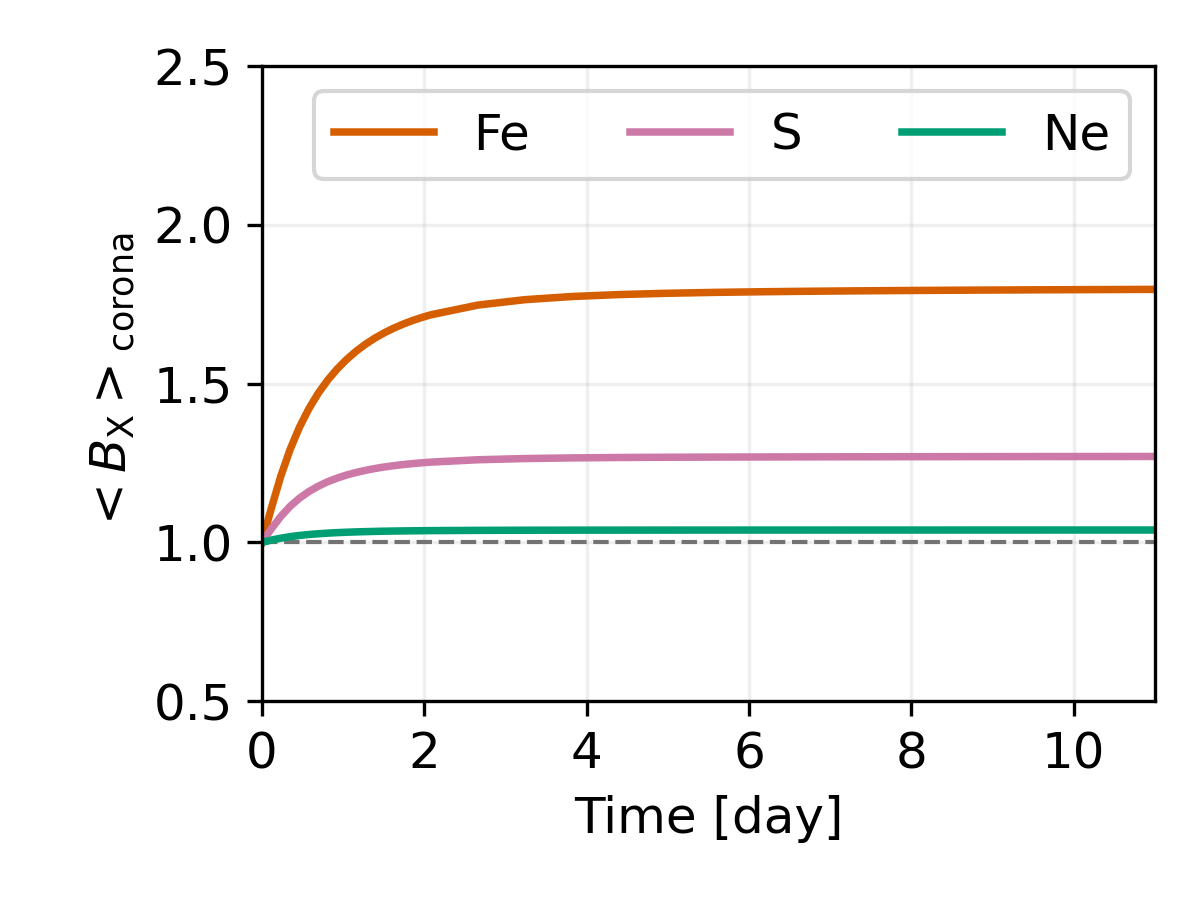}
    \caption{Time evolution of the spatially averaged coronal FIP bias, $\langle B_X \rangle_{\rm corona}$, for representative elements in the Alfv\'{e}n-wave model.}
    \label{fig:tseries_bias_alfven}
    \end{minipage}
    \hfill
    \begin{minipage}[t]{0.48\textwidth}
    \centering
    \includegraphics[width=\linewidth]{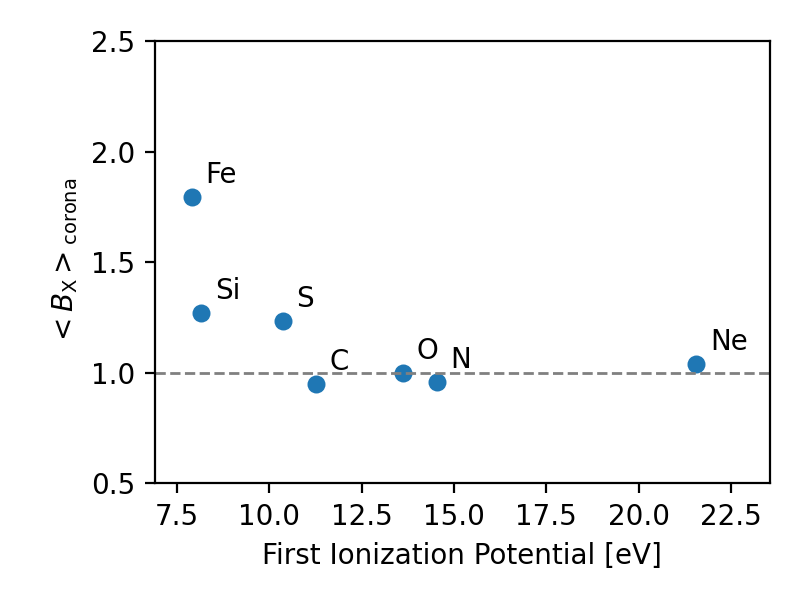}
    \caption{FIP bias, $\langle B_X \rangle_{\rm corona}$, at the steady state as a function of the first ionization potential in the Alfv\'{e}n-wave model.}
    \label{fig:fip_vs_bias_alfven}
    \end{minipage}
\end{figure*}

\subsection{Initial and boundary conditions} \label{subsec:init_boundary}

To investigate the temporal development of elemental fractionation, we initialize each element \(X\) with a spatially uniform photospheric abundance.
At $t=0$, the drift velocity $u_{\mathrm{X}}$ is set to zero. 
The background ionization fraction and the ponderomotive acceleration profiles are kept fixed during the calculations.
We adopt closed boundary conditions at both photospheric footpoints, ensuring that the total mass of each element is conserved within the loop.

We employ a non-uniform spatial grid along the loop. 
The spatial resolution is set to $\Delta s = 40\,\mathrm{km}$ in the lower atmosphere and is relaxed to $\Delta s = 200\,\mathrm{km}$ in the corona. 
Around the transition region, where the ponderomotive acceleration develops a narrow peak, the grid is locally refined to $\Delta s = 1.0\,\mathrm{km}$.
The grid spacing is smoothly interpolated in the intermediate region between them.

\section{Results} \label{sec:results}

\subsection{Overview}

We present the results of our element-transport calculations, investigating the FIP effect driven by Alfv\'{e}n and kink waves.
Section~\ref{sec_frac_alfven} focuses on the fractionation driven by Alfv\'{e}n waves using the ponderomotive acceleration model described in Section~\ref{subsubsec:alfven_waves} as a benchmark. 
Section~\ref{sec_frac_kink} presents the corresponding results for kink waves, based on our newly formulated acceleration model presented in Section~\ref{subsubsec:kink_waves}. 
We also examine the parameter dependence of the kink-wave model, focusing on how the resulting elemental fractionation is controlled by flux-tube parameters.

We quantify the fractionation of each element by defining the local FIP bias as a function of position $s$ and time $t$:
\begin{equation}
B_{\mathrm{X}}(s, t) \equiv \frac{[\mathrm{X/O}](s, t)}{[\mathrm{X/O}]_{\mathrm{photo}}},
\end{equation}
where $[\mathrm{X/O}](s, t)$ is the local abundance ratio of element X to oxygen at a given location and time, and $[\mathrm{X/O}]_{\mathrm{photo}}$ is the corresponding photospheric value.
With this definition, $B_{\mathrm{X}}(s, t) = 1$ indicates that the local abundance ratio equals the photospheric value. 
$B_{\mathrm{X}}(s, t) > 1$ represents a local enrichment of element X relative to oxygen compared to the photosphere.

In our calculations, the atmosphere initially possesses a homogeneous photospheric composition. 
The FIP bias subsequently evolves over time as some elements are transported along the loop. 
Figure~\ref{fig:feo_multi_time} illustrates this evolution for the Alfv\'{e}n-wave model using the spatial distribution of the Fe/O bias, $B_{\mathrm{Fe}}(s)$, at several times.
The enhancement first develops around the upper chromosphere and lower corona and then gradually extends throughout the coronal part of the loop.
At the same time, a temporary depletion appears immediately below the enhanced region as Fe is transported upward.
Diffusion gradually smooths this local depletion and redistributes the fractionated material throughout the corona, leading to a nearly uniform abundance profile as the system approaches a steady state.

To evaluate the elemental fractionation within the coronal loop, we define the spatially averaged FIP bias within the corona:
\begin{equation}
\langle B_{\mathrm{X}} \rangle_{\mathrm{corona}} 
= \frac{1}{s_2 - s_1} \int_{s_1}^{s_2} B_{\mathrm{X}}(s, t) \, ds,
\end{equation}
where \(s_1\) and \(s_2\) denote the boundaries of the coronal part of the loop, set to \(s_1=10\,{\rm Mm}\) and \(s_2=190\,{\rm Mm}\), respectively.

\subsection{Fractionation driven by Alfv\'{e}n waves}
\label{sec_frac_alfven}

Figure~\ref{fig:tseries_bias_alfven} shows the time evolution of $\langle B_{\mathrm{X}} \rangle_{\mathrm{corona}}$ for Fe, S, and Ne, which serve as representative \mbox{low-,} intermediate-, and high-FIP elements, respectively.
$\langle B_{\mathrm{Fe}} \rangle_{\mathrm{corona}}$ gradually increases after the onset of the calculation.
This gradual rise demonstrates that elemental fractionation is effectively driven by the ponderomotive force associated with Alfv\'{e}n waves.
$\langle B_{\mathrm{Fe}} \rangle_{\mathrm{corona}}$ increases rapidly during the first $\sim 30$ hours and then gradually approaches a steady-state value.
This timescale is broadly consistent with observational studies showing that substantial FIP fractionation can develop within tens of hours to a few days after magnetic-flux emergence \citep[e.g.,][]{Widing2001}.
The resulting steady-state value is $\langle B_{\mathrm{Fe}} \rangle_{\mathrm{corona}} \sim 1.8$.

In contrast, $\langle B_{\mathrm{S}} \rangle_{\mathrm{corona}}$ increases only up to $\sim 1.25$, while $\langle B_{\mathrm{Ne}} \rangle_{\mathrm{corona}}$ remains close to unity throughout the calculation.
The moderate enhancement of $\langle B_{\mathrm{S}} \rangle_{\mathrm{corona}}$ reflects the intermediate ionization behavior of S in the chromosphere.
Ne remains mostly neutral in the chromosphere and is therefore only weakly affected by the ponderomotive force.
These differentiated trends are consistent with the abundance patterns typically observed in the quiet solar atmosphere \citep[e.g.,][]{Feldman1992}.

Figure~\ref{fig:fip_vs_bias_alfven} displays the steady-state values of $\langle B_{\mathrm{X}} \rangle_{\mathrm{corona}}$ of all considered elements as a function of their first ionization potential.
Elements with a lower FIP systematically exhibit larger FIP biases.
This confirms that the Alfv\'{e}n-wave model successfully reproduces FIP-dependent abundance pattern characteristic of the solar atmosphere.

\subsection{Fractionation driven by kink waves}
\label{sec_frac_kink}

\begin{figure*}[t]
    \centering

    \begin{minipage}[t]{0.48\textwidth}
    \centering
    \includegraphics[width=\linewidth]{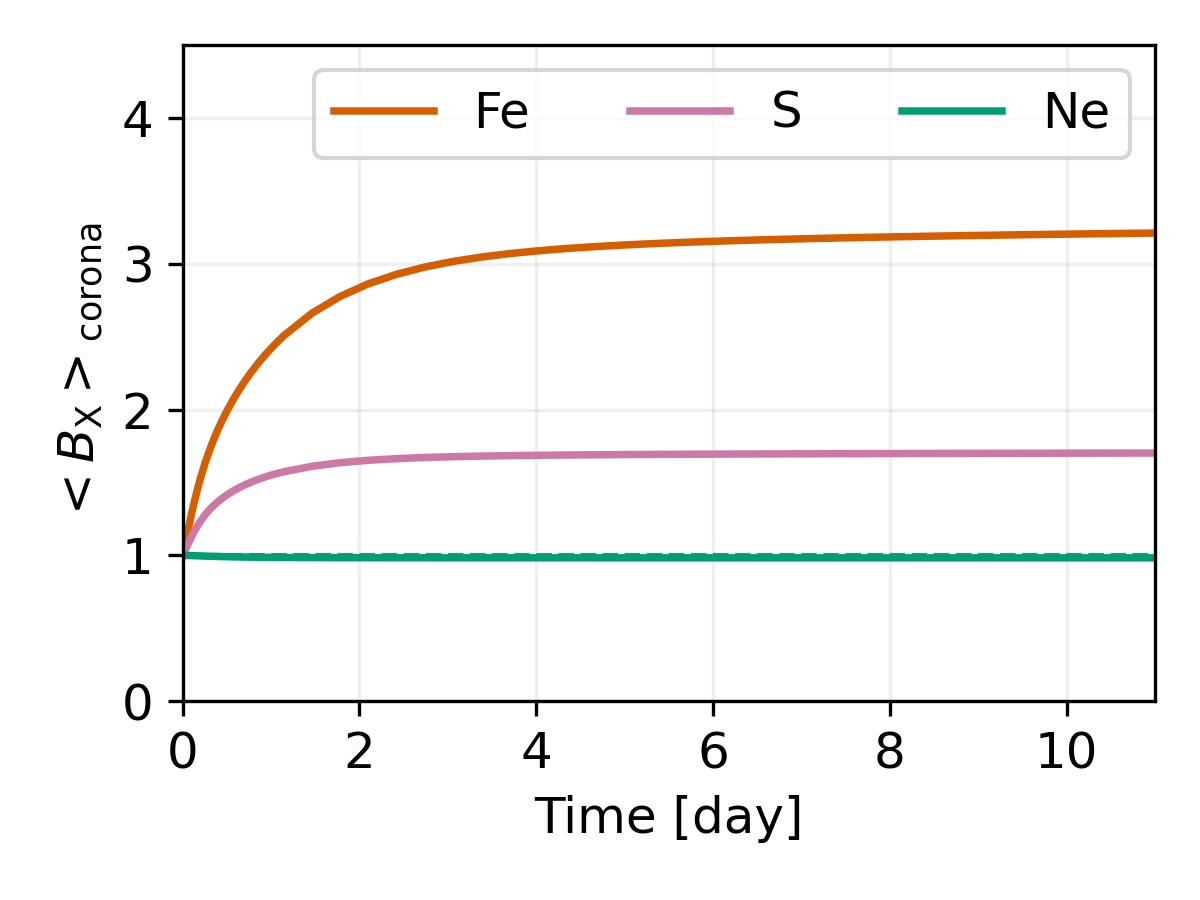}
    \caption{Time evolution of the spatially averaged coronal FIP bias, $\langle B_X \rangle_{\rm corona}$, for representative elements in the kink-wave model.}
    \label{fig:tseries_bias_kink}
    \end{minipage}
    \hfill
    \begin{minipage}[t]{0.48\textwidth}
    \centering
    \includegraphics[width=\linewidth]{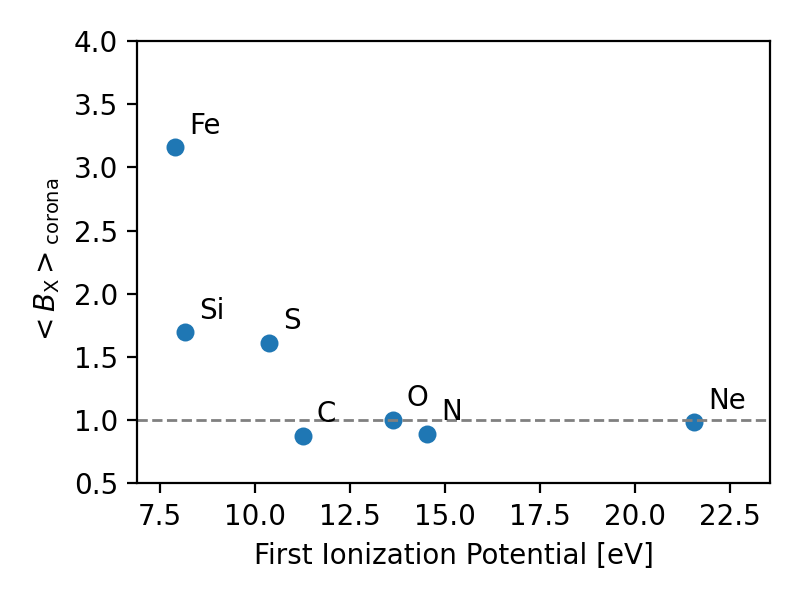}
    \caption{FIP bias, $\langle B_X \rangle_{\rm corona}$, at the steady state as a function of the first ionization potential in the kink-wave model.}
    \label{fig:fip_vs_bias_kink}
    \end{minipage}
\end{figure*}

Figure~\ref{fig:tseries_bias_kink} shows the time evolution of the FIP biases produced by kink waves.
Similar to the Alfv\'{e}n-wave case, $\langle B_{\mathrm{Fe}} \rangle_{\mathrm{corona}}$ increases rapidly during the first $\sim 50$~hours and subsequently evolves more slowly toward its steady-state value.
This longer approach to steady state may partly reflect the larger final enhancement reached in the kink-wave case.
At steady state, $\langle B_{\mathrm{Fe}} \rangle_{\mathrm{corona}} \sim 3.2$.
$\langle B_{\mathrm{S}} \rangle_{\mathrm{corona}}$ exhibits a moderate enhancement, whereas $\langle B_{\mathrm{Ne}} \rangle_{\mathrm{corona}}$ remains close to unity throughout the calculation.
The enhancement of low- and intermediate-FIP elements in the kink-wave model results from the ponderomotive acceleration concentrated in the upper chromosphere 
and transition region (Figure~\ref{fig:energy_density}).

Figure~\ref{fig:fip_vs_bias_kink} displays the steady-state FIP biases as a function of the first ionization potential.
As in the Alfv\'{e}n-wave model, elements with a lower first ionization potential systematically show larger FIP biases.
These results demonstrate that kink waves can also produce a clear, FIP-dependent abundance pattern 
consistent with the characteristics of the solar FIP effect.

The efficiency of the elemental fractionation depends on the physical properties of the kink-wave guides.
To investigate this, we conduct elemental transport calculations driven by kink waves under various filling factors and density contrasts. 
Specifically, we examine filling factors of $f = 0.05, 0.1,$ and $0.3$, and density contrasts of $\rho_{\mathrm{i}}/\rho_{\mathrm{e}} = 2.0, 5.0,$ and $10$.

\begin{figure*}
    \centering
    \includegraphics[width=\textwidth]{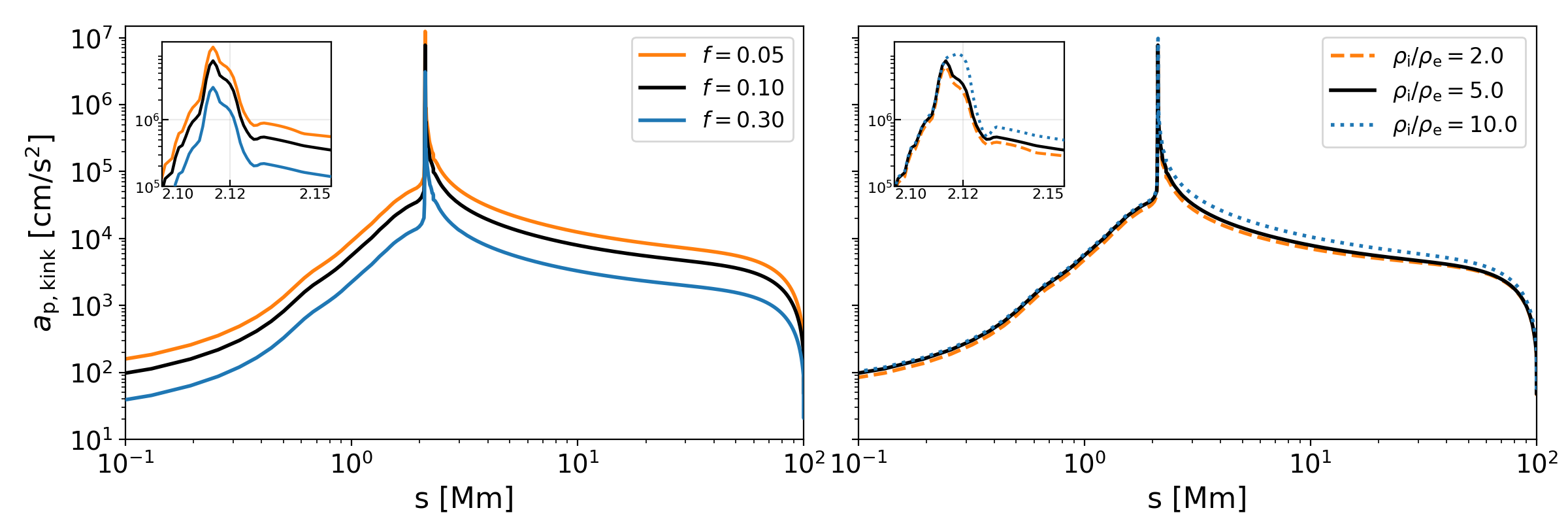}
    \caption{Comparison of the kink ponderomotive acceleration profiles for different parameters. (Left) Dependence on the filling factor. (Right) Dependence on the density contrast.}
    \label{fig:ap_kink}
\end{figure*}
\begin{figure*}
    \centering
    \includegraphics[width=\textwidth]{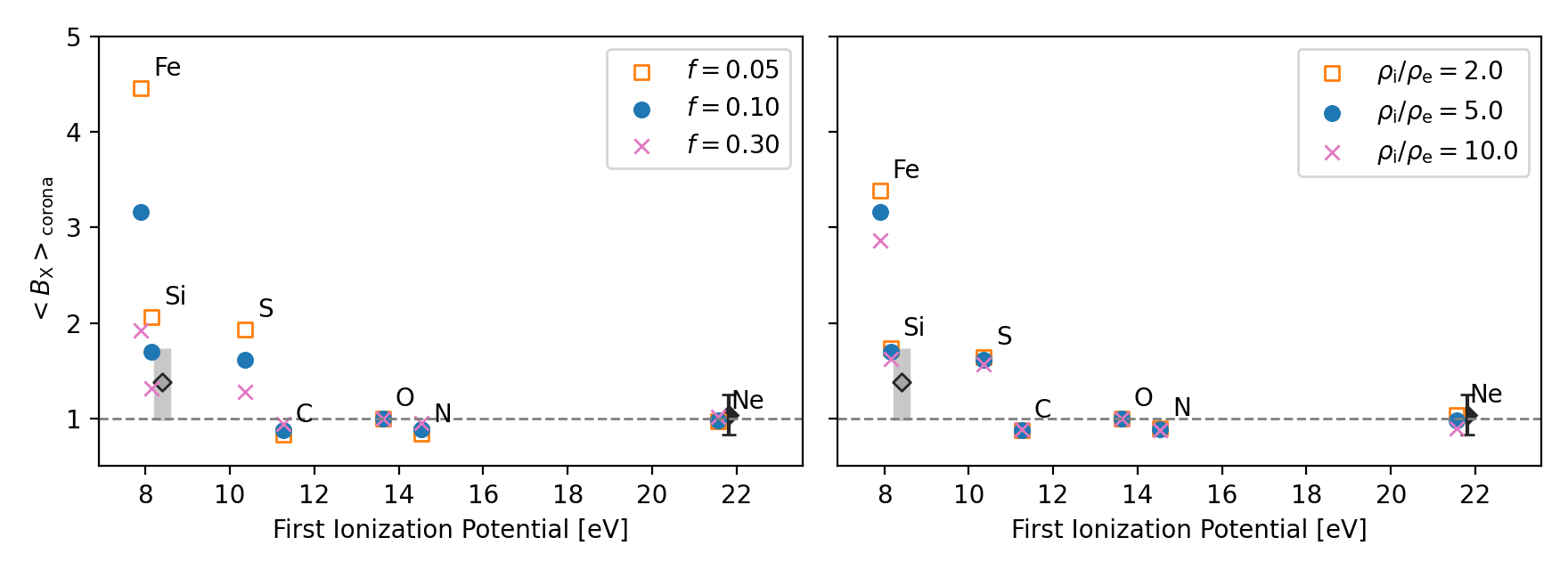}
    \caption{FIP bias at the steady state as a function of the first ionization potential for different kink-wave parameters. (Left) Dependence on the filling factor, where the density contrast is fixed at $\rho_{\mathrm{i}}/\rho_{\mathrm{e}} = 5.0$. (Right) Dependence on the density contrast, where the filling factor is fixed at $f = 0.1$. The diamonds show quiet-Sun abundance measurements for Si and Ne. For Si, the diamond indicates the median bias derived from the measurements of \citet{Vadawale2021}, and the vertical bar represents the range among the observing periods. For Ne, the diamond and error bar show the value and uncertainty derived from the Ne/O measurement of \citet{Young2018}. The observational points are horizontally offset by 0.25 eV for clarity.}
    \label{fig:fip_vs_bias_kinkparam}
\end{figure*}

The resulting ponderomotive acceleration profiles for these different parameter combinations are shown in Figure~\ref{fig:ap_kink}.
In the left panel, it is clearly seen that a smaller filling factor yields a higher ponderomotive acceleration.
This is because the wave energy becomes more concentrated within the magnetic flux tube as the filling factor decreases.

In contrast to the filling factor, the density contrast exerts only a minor effect on the ponderomotive acceleration (the right panel of Figure~\ref{fig:ap_kink}).
Because the ponderomotive acceleration primarily depends on the spatial gradient of the wave velocity amplitude, the density contrast plays only a secondary role in controlling the resulting elemental fractionation.

These parametric trends in the acceleration profiles are directly reflected in the final FIP fractionation patterns, as shown in Figure~\ref{fig:fip_vs_bias_kinkparam}.
Specifically, $\langle B_{\mathrm{X}} \rangle_{\mathrm{corona}}$ for low-FIP elements varies significantly with the filling factor, with a smaller filling factor yielding a larger $\langle B_{\mathrm{X}} \rangle_{\mathrm{corona}}$.
In contrast, the density contrast exhibits a minimal impact on the results; although $\langle B_{\mathrm{Fe}} \rangle_{\mathrm{corona}}$ shows a slight variation, $\langle B_{\mathrm{X}} \rangle_{\mathrm{corona}}$ for the other elements shows almost no significant change.

To compare our predictions with observations representative of the adopted quiet-Sun atmosphere, we overplot the Si and Ne abundance measurements in Figure~\ref{fig:fip_vs_bias_kinkparam}.
For Si, we use the measurements reported by \citet{Vadawale2021}.
Their Si/H abundances are converted to $\langle B_{\mathrm{Si}}\rangle_{\mathrm{corona}}$ using the photospheric abundance adopted in this work and assuming that O remains close to its photospheric abundance.
This gives a median value of $\langle B_{\mathrm{Si}}\rangle_{\mathrm{corona}}=1.38$, with a range of $0.98$--$1.74$ among the observing periods.
For Ne, we use the transition-region Ne/O measurement of \citet{Young2018}, which corresponds to $\langle B_{\mathrm{Ne}}\rangle_{\mathrm{corona}}=1.04\pm0.21$ when normalized by the photospheric Ne/O ratio adopted here.

The observed Si bias overlaps with part of the range predicted by the kink-wave models, whereas the observed Ne bias is consistent with the near-unity values obtained in all cases.
The stronger sensitivity of the Si bias to the filling factor suggests that abundance measurements may provide a useful constraint on the filling factor.

\section{Discussion and Summary} 
\label{sec:summary}

In this paper, we investigated the FIP effect associated with both Alfv\'{e}n and kink waves using element-transport calculations.
We formulated the ponderomotive acceleration specifically driven by kink waves.
By employing prescribed wave energy density profiles, we solved the transport equations for various elements along a one-dimensional coronal loop to examine how the abundance patterns evolve from an initially homogeneous photospheric composition.
Our calculations demonstrated that both wave models successfully produce a clear, FIP-dependent abundance pattern as observed in the solar atmosphere: low-FIP elements are enhanced, whereas high-FIP elements keep close to their photospheric abundances.
These results suggest that kink waves are capable of producing the FIP effect through the ponderomotive force.

For the kink-wave model, we found that the ponderomotive acceleration is highly sensitive to the filling factor of the flux tube.
The peak value of the acceleration is elevated as the filling factor decreases, resulting in a larger enhancement of low-FIP elements in the corona.
On the other hand, the density contrast between the inside and outside of the flux tube has a relatively minor effect on the coronal abundance patterns.

The strong dependence on the filling factor also has implications for the recent observations by \citet{Lee2025}, who detected chromospheric transverse MHD waves with a mean velocity amplitude of $0.7$ km s$^{-1}$ in regions associated with FIP fractionation.
A smaller filling factor can enhance the wave energy density and ponderomotive acceleration within individual flux tubes, suggesting that waves with such observed amplitudes may still be capable of driving FIP fractionation.
At the same time, a small filling factor may reduce the observed amplitude through line-of-sight integration and unresolved spatial averaging.
The filling factor therefore plays a key role in connecting observed transverse-wave amplitudes with coronal abundance fractionation.

The abundance patterns obtained in our calculations are broadly consistent with quiet-Sun observations, which generally show modest enhancements of low-FIP elements while high-FIP elements remain close to their photospheric abundances \citep[e.g.,][]{DelZanna2018, Young2018, Vadawale2021}.
More importantly, the dependence of the modeled fractionation on the kink-wave parameters indicates that abundance measurements can potentially be used to probe flux-tube properties, particularly the filling factor (Figure~\ref{fig:fip_vs_bias_kinkparam}).
Spatially resolved abundance measurements of coronal structures would allow a more direct test of this predicted dependence.
Such measurements could also be used to search for transverse variations in the FIP bias that may be associated with the transverse structure of kink waves, which are not captured by the present one-dimensional model.

In the present model, wave propagation is treated using simplified approximations, and the effects of wave damping and reflection are not fully accounted for.
For Alfv\'{e}n waves, \citet{Laming2009} developed a non-WKB treatment of wave propagation and showed that reflection and transmission through the chromosphere can strongly modify the magnitude and spatial distribution of the ponderomotive acceleration. 
This treatment also leads to a saturation of the FIP fractionation, a behavior that is not captured by our present formulation. 
In addition, whereas our model considers only upward-propagating waves launched from the photosphere, previous non-WKB models indicate that Alfv\'{e}n waves of coronal origin may be more favorable for producing the regular solar FIP pattern. 
Extending our treatment to include damping, reflection, and resonant wave transport for both Alfv\'{e}n and kink waves is therefore an important next step. 
Such an extension would allow a more self-consistent determination of the wave field and the resulting ponderomotive acceleration in a stratified coronal loop.

The efficiency of the elemental fractionation also depends sensitively on the physical structure of the chromosphere.
In the present model, the background atmospheric profiles, such as temperature and density, are kept fixed in time.
In reality, however, these structures evolve dynamically in response to heating and mass transport driven by wave dissipation and magnetic reconnection.
The evolving background atmosphere can also modify the wave fields and the resulting ponderomotive acceleration.
Furthermore, \cite{Dahlburg2016} demonstrated that intermittent magnetic reconnection can produce temporal fluctuations in the ponderomotive acceleration. 
Such dynamic effects may influence the evolution of the coronal abundance pattern.
Therefore, MHD simulations that self-consistently solve the co-evolution of the background atmosphere and wave fields are necessary to describe the time-dependent coupling between element transport and atmospheric dynamics.

Such dynamic effects may also influence the timescale of coronal abundance evolution.
In our calculations, the Fe/O bias increases rapidly during the first few tens of hours and subsequently approaches its steady state more gradually (Sections \ref{sec_frac_alfven} and \ref{sec_frac_kink}). 
Some observational studies have reported more rapid FIP bias evolution, with significant enhancements developing within several hours to a day after active-region emergence \citep{Baker2018,Mondal2023}. 
Recent hydrodynamic simulations have also shown that chromospheric evaporation can rapidly transport pre-fractionated plasma into the corona \citep{Benavitz2025, Reep2026}. 
Such plasma flows may therefore accelerate the evolution of coronal abundances compared with our static-atmosphere calculation.

While our calculations are based on a quiet-Sun atmospheric model, observations have reported distinct abundance patterns in different solar regions, such as active regions and coronal holes \citep[e.g.,][]{Doschek2019, Katsuda2020}, as well as in other stars \citep[e.g.,][]{Audard2003, Wood2006, Wood2012}.
These temperature and density structures vary significantly among different solar features and stellar atmospheres, depending on parameters such as effective temperature, surface gravity, and magnetic activity. 
Consequently, both the magnitude and the sign of the ponderomotive acceleration (i.e., FIP versus inverse FIP effects) may depend on these regional and stellar properties.
Extending the present theoretical framework to various stellar atmospheric models will provide a useful path to examine how wave-driven chemical fractionation operates across a broader range of magnetized stellar atmospheres.

\begin{acknowledgments}
H.W. is supported by JSPS KAKENHI grant Nos. JP24KJ0151 and JP26K17205.
TVD received financial support from the Flemish Government under the long-term structural Methusalem funding program, project SOUL: Stellar evolution in full glory, grant METH/24/012 at KU Leuven. 
The research that led to these results was subsidised by the Belgian Federal Science Policy Office through the contract B2/223/P1/CLOSE-UP. It is also part of the DynaSun project and has thus received funding under the Horizon Europe programme of the European Union under grant agreement (no. 101131534). 
L.B. received financial support from the Flemish Government under the long-term structural Methusalem funding program, project SOUL: Stellar evolution in full glory, grant METH/24/012 at KU Leuven.
A.S.H.T. acknowledges funding from the UPSaclaySTAR-Phy programme under the Marie Skłodowska-Curie Actions (MSCA COFUND), Grant Agreement No. 101216532. Co-funded by the European Union. 
Views and opinions expressed are however those of the author(s) only and do not necessarily reflect those of the European Union or the REA. Neither the European Union nor the REA can be held responsible for them.
\end{acknowledgments}

%



\appendix

\section{Hybrid ionization model} \label{appendix:ion_model}

\subsection{Ionization Balance under Local Thermodynamic Equilibrium} \label{appendix:ion_model_lte}

Near the photosphere, we estimate the ionization fraction using the Saha equation to represent the ionization balance under local thermodynamic equilibrium (LTE). 
For simplicity, we assume a single-stage ionization equilibrium between the neutral and singly ionized states. 
Multiple ionization stages and detailed partition functions are omitted in this layer, assuming that the ground states are dominant at the corresponding temperatures.

For an element $\mathrm{X}$, the Saha ratio is defined as
\begin{equation}
    R_{\rm Saha,X} \equiv \frac{n_{\rm X^+}}{n_{\rm X^0}}.
\end{equation}
The single-stage Saha equation yields
\begin{equation}
    R_{\rm Saha,X} = \frac{2}{\nelec} \left( \frac{2\pi m_{\rm e} k_{\rm B} T}{h^2} \right)^{3/2} \frac{g_{\rm X^+}}{g_{\rm X^0}} \exp\left( -\frac{\chi_{\rm X}}{k_{\rm B}T} \right),
\end{equation}
where $\nelec$ is the electron number density, $T$ is the gas temperature, and $\chi_{\rm X}$ is the first ionization potential. 
The ratio $g_{\rm X^+}/g_{\rm X^0}$ denotes the statistical-weight ratio between the singly ionized and neutral ground states.

The LTE ionization fraction is then evaluated as
\begin{equation}
    \xi_{\rm X}^{\rm LTE} = \frac{R_{\rm Saha,X}}{1+R_{\rm Saha,X}}.
\end{equation}
In our model, $g_{\rm X^+}/g_{\rm X^0}$ is treated as a constant factor without explicitly calculating temperature-dependent level populations or full partition functions.

\subsection{Photoionization Equilibrium} \label{appendix:ion_model_photo}

In the chromosphere, the ionization fraction is determined from local photoionization equilibrium (PE). 
At each spatial grid point along the coordinate $s$, we solve the balance between ionization and recombination transitions between the neutral and singly ionized states. 
The PE ionization fraction is defined as
\begin{equation}
    \xi_{\rm X}^{\rm ph} = \frac{n_{\rm X^+}}{n_{\rm X^0}+n_{\rm X^+}} = \frac{R_{\rm ion,X}}{R_{\rm ion,X}+R_{\rm neu,X}},
\end{equation}
where $R_{\rm ion,X}$ and $R_{\rm neu,X}$ are the ionization and recombination rates per particle, respectively.

For most elements, the ionization and recombination processes comprise photoionization, electron-impact ionization, and radiative recombination. 
The corresponding rates are formulated as
\begin{align}
    R_{\rm ion,X} &= \GamX + \CX \nelec, \\
    R_{\rm neu,X} &= \alphaX \nelec,
\end{align}
where $\GamX$ is the photoionization rate, $\CX$ is the electron-impact ionization rate coefficient, and $\alphaX$ is the total recombination rate coefficient. 
The resulting photoionization-equilibrium fraction is expressed as
\begin{equation}
    \xi_{\rm X}^{\rm ph} = \frac{\GamX + \CX \nelec}{\GamX + \CX \nelec + \alphaX \nelec}.
\end{equation}

The photoionization rate is computed via
\begin{equation}
    \GamX(s) = \int_{\nu_{\rm th,X}}^{\infty} \frac{4\pi J_\nu(s)}{h\nu} \sigma_{\rm X}(\nu) \, d\nu,
\end{equation}
where $J_\nu(s)$ is the mean intensity of the radiation field, $\sigma_{\rm X}(\nu)$ is the photoionization cross section of neutral $\mathrm{X}$, and $h\nu_{\rm th,X} = \chi_{\rm X}$ is the threshold energy. 
We adopt the analytical fits from \citet{Verner1996} for the photoionization cross sections.

The radiation field is approximated as the sum of upward photospheric radiation and downward coronal/EUV radiation:
\begin{equation}
    J_\nu(s) = J_{\nu,{\rm ph}}(s) + J_{\nu,{\rm EUV}}(s).
\end{equation}
These components are attenuated by neutral hydrogen opacity according to
\begin{align}
    J_{\nu,{\rm ph}}(s) &= J_{\nu,{\rm ph},0} \exp\left[-\tau_{\nu,{\rm bot}}(s)\right], \\
    J_{\nu,{\rm EUV}}(s) &= J_{\nu,{\rm EUV},0} \exp\left[-\tau_{\nu,{\rm top}}(s)\right].
\end{align}
The unattenuated incident spectra, $J_{\nu,{\rm ph},0}$ and $J_{\nu,{\rm EUV},0}$, are taken from the 2008 Whole Heliosphere Interval (WHI) solar irradiance reference spectrum \citep{Woods2009}. 
The irradiance at 1 au is converted to the corresponding solar-surface intensity.
For the photospheric component, we adopt a geometrical dilution factor of \(1/2\), appropriate near the solar surface, 
while for the EUV component the factor \(1/2\) represents the downward-propagating half of the radiation field.
We integrate this reference spectrum over the ranges $116$--$310\,\mathrm{nm}$ for the photospheric component and $0.1$--$105\,\mathrm{nm}$ for the coronal/EUV component.
The upper wavelength limit does not affect the calculated photoionization rates, since photons at these wavelengths have energies below the first-ionization thresholds of the species considered here.

The optical depths are evaluated by integrating the neutral hydrogen number density, $n_{\rm H^0}(s)$, along the path:
\begin{align}
    \tau_{\nu,{\rm bot}}(s) &= \sigma_{\rm H}(\nu) \int_{s_{\rm bot}}^{s} n_{\rm H^0}(s')\,ds', \\
    \tau_{\nu,{\rm top}}(s) &= \sigma_{\rm H}(\nu) \int_{s}^{s_{\rm top}} n_{\rm H^0}(s')\,ds',
\end{align}
where $\sigma_{\rm H}(\nu)$ is the photoionization cross section of neutral hydrogen.
We use the ground-state H I photoionization cross section for the attenuation.
Therefore, for photons below the H I ionization threshold (13.6 eV), including most of the photospheric component relevant to the low-FIP species, \(\sigma_{\rm H\,I}=0\) and the attenuation factor is effectively unity.

For oxygen, we additionally include charge exchange with hydrogen, where $n_{\rm H^0}$ and $n_{\rm H^+}$ denote the number densities of neutral hydrogen and protons, respectively. This modifies the rates to
\begin{align}
    R_{\rm ion,O} &= \Gamma_{\rm O} + C_{\rm O} \nelec + n_{\rm H^+} k_{\rm cx,ion}, \\
    R_{\rm neu,O} &= \alpha_{\rm O} \nelec + n_{\rm H^0} k_{\rm cx,rec},
\end{align}
where $k_{\rm cx,ion}$ and $k_{\rm cx,rec}$ are the temperature-dependent charge-exchange rate coefficients. 
We adopt the O--H charge-transfer rates from \citet{Stancil1999}. 
The final oxygen ionization fraction under PE is given by
\begin{equation}
    \xi_{\rm O}^{\rm ph} = \frac{\Gamma_{\rm O} + C_{\rm O} \nelec + n_{\rm H^+} k_{\rm cx,ion}}{\Gamma_{\rm O} + C_{\rm O} \nelec + n_{\rm H^+} k_{\rm cx,ion} + \alpha_{\rm O} \nelec + n_{\rm H^0} k_{\rm cx,rec}}.
\end{equation}
Charge exchange is neglected for all other elements in our model,
although charge-transfer reactions can also affect the ionization balance of other low-FIP elements \citep{Laming2015}.

Several additional physical processes may further refine the chromospheric ionization balance. 
Density-dependent suppression of dielectronic recombination can shift the ionization balance toward higher ionization at finite electron densities \citep{Nikolic2013,Nikolic2018,DelZanna2018}. 
Photoionization by locally trapped Ly\(\alpha\) radiation may also modify the chromospheric ionization balance \citep{Laming2015}. 

\subsection{Collisional ionization equilibrium} \label{appendix:ion_model_cie}

In the transition region and corona, the ionization fraction is estimated assuming collisional ionization equilibrium (CIE), where the ionization state is governed by the balance between electron-impact ionization and recombination. 
For a simplified single-stage balance, this condition satisfies
\begin{equation}
    n_{\rm X^0} \nelec C_{\rm X}(T) = n_{\rm X^+} \nelec \alpha_{\rm X}(T),
\end{equation}
where $C_{\rm X}(T)$ is the electron-impact ionization rate coefficient and $\alpha_{\rm X}(T)$ is the total recombination rate coefficient, including radiative and dielectronic processes, yielding
\begin{equation}
    \frac{n_{\rm X^+}}{n_{\rm X^0}} = \frac{C_{\rm X}(T)}{\alpha_{\rm X}(T)}.
\end{equation}

In the actual transport calculation, we bypass the single-stage approximation and directly employ the multi-stage CIE ion fractions tabulated in the CHIANTI atomic database \citep{Dere1997,Dere2009,Dere2023}. 
Because our transport equations follow only the neutral and total ionized populations, the effective CIE ionization fraction is implemented as
\begin{equation}
    \xiXcie(T) = 1 - f_{X^0}^{\rm CIE}(T),
\end{equation}
where $f_{X^0}^{\rm CIE}(T)$ is the neutral fraction extracted from the CHIANTI tables.

\subsection{Connection of Ionization Regimes} \label{appendix:ion_model_connection}

\begin{figure}
    \centering
    \includegraphics{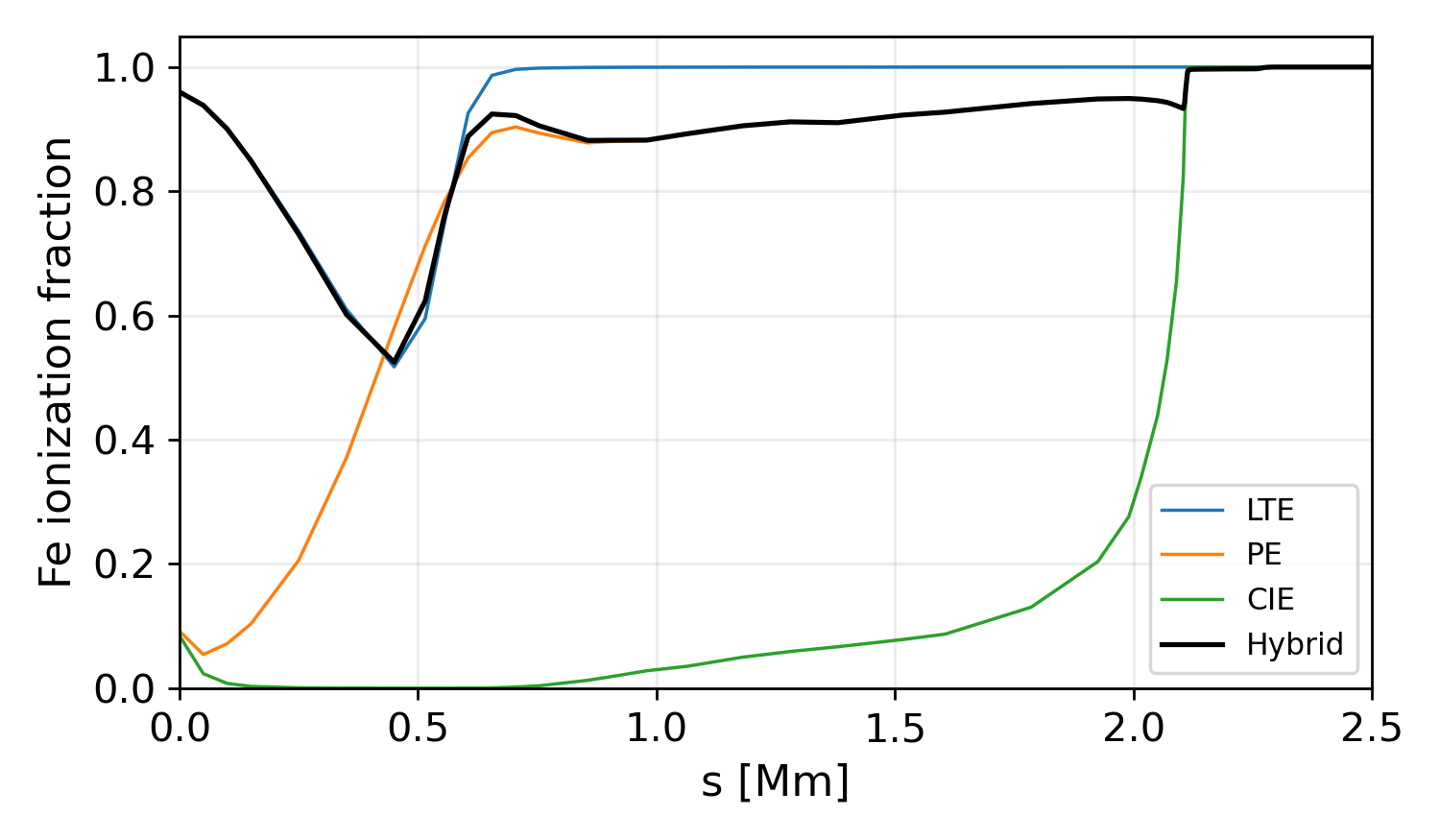}
    \caption{Fe ionization fraction as a function of position $s$ along the loop, showing the comparison between different ionization models and the resulting hybrid profile. The blue, orange, and green solid lines represent the ionization fractions calculated under local thermodynamic equilibrium (LTE; Section~\ref{appendix:ion_model_lte}), photoionization equilibrium (PE; Section~\ref{appendix:ion_model_photo}), and collisional ionization equilibrium (CIE; Section~\ref{appendix:ion_model_cie}), respectively. The thick black solid line denotes the hybrid ionization fraction ($\xi_{\rm Fe}^{\rm hybrid}$), constructed using the spatial- and temperature-dependent transition functions (Section~\ref{appendix:ion_model_connection}).}
    \label{fig:fe_ionfrac}
\end{figure}

We construct a hybrid ionization fraction using continuous transition functions. 
First, we define a height-dependent weight function $w_{\rm Saha}(z)$ to smoothly transition from the LTE state in the photosphere to the PE state in the chromosphere. We adopt a hyperbolic tangent function formulated as
\begin{equation}
    w_{\rm Saha}(z) = \frac{1}{2} \left[ 1 - \tanh \left( \frac{z - z_{\rm LTE}}{\Delta z_{\rm LTE}} \right) \right],
\end{equation}
where $z$ is the height from the photosphere, $z_{\rm LTE}$ is the transition height, and $\Delta z_{\rm LTE}$ represents the transition width. 
By definition, this weight function satisfies $w_{\rm Saha} \to 1$ in the deep atmosphere ($z \ll z_{\rm LTE}$) and $w_{\rm Saha} \to 0$ in the upper atmosphere ($z \gg z_{\rm LTE}$).
Using this weight, the blended ionization fraction in the lower solar atmosphere, $\xi_{\rm X}^{\rm low}$, is constructed as
\begin{equation}
    \xi_{\rm X}^{\rm low} = w_{\rm Saha}(z) \xi_{\rm X}^{\rm LTE} + \left[ 1 - w_{\rm Saha}(z) \right] \xi_{\rm X}^{\rm ph}.
\end{equation}

Next, to connect this lower-atmosphere ionization fraction with the coronal CIE state at high temperatures, we introduce a temperature-dependent weight function $w_{\rm CIE}(T)$:
\begin{equation}
    w_{\rm CIE}(T) = \frac{1}{2} \left[ 1 + \tanh \left( \frac{\log_{10} T - \log_{10} T_{\rm CIE}}{\Delta \log_{10} T} \right) \right],
\end{equation}
where $T_{\rm CIE}$ is the transition temperature to the coronal CIE regime, and $\Delta \log_{10} T$ is the corresponding transition width in logarithmic temperature space.

The global hybrid ionization fraction $\xi_{\rm X}^{\rm hybrid}$ for an element $\mathrm{X}$ is then evaluated by blending $\xi_{\rm X}^{\rm low}$ and the CIE fraction $\xi_{\rm X}^{\rm CIE}$ as follows:
\begin{align}
    \xi_{\rm X}^{\rm hybrid} &= \left[ 1 - w_{\rm CIE}(T) \right] \xi_{\rm X}^{\rm low} + w_{\rm CIE}(T) \xi_{\rm X}^{\rm CIE} \nonumber \\
    &= \left[ 1 - w_{\rm CIE}(T) \right] \left[ w_{\rm Saha}(z) \xi_{\rm X}^{\rm LTE} + \left(1 - w_{\rm Saha}(z)\right) \xi_{\rm X}^{\rm ph} \right] + w_{\rm CIE}(T) \xi_{\rm X}^{\rm CIE}.
\end{align}

In our transport calculation, we adopt the following default values for the transition parameters:
\begin{align}
    z_{\rm LTE} &= 600\,\mathrm{km}, \quad \Delta z_{\rm LTE} = 150\,\mathrm{km}, \\
    \log_{10} T_{\rm CIE} &= 5.0, \quad \Delta \log_{10} T = 0.25.
\end{align}
These values ensure that the ionization state represents LTE near the photosphere ($z \lesssim 400\,\mathrm{km}$), switches to photoionization equilibrium in the mid-chromosphere, and smoothly merges into the collisional ionization equilibrium in the transition region and corona ($T \gtrsim 10^5\,\mathrm{K}$).

Figure~\ref{fig:fe_ionfrac} displays the ionization fraction of iron (Fe) as a function of position along the loop. 
We compare the ionization fractions calculated under the LTE, PE, and CIE models (the blue, orange, and green lines, respectively). 
The hybrid formulation (black line) smoothly interpolates among these three models. 
In our model, the PE regime plays a dominant role in determining the ionization states within the atmospheric region where elemental fractionation occurs.

\bibliography{ref}{}
\bibliographystyle{aasjournalv7}



\end{document}